\documentclass[11pt,reqno]{amsart}
\usepackage{amssymb,graphicx,mathrsfs}
\usepackage{enumitem}
\usepackage[authoryear,round]{natbib}
\usepackage[hidelinks]{hyperref}
\usepackage[T1,OT1]{fontenc}
\usepackage{tikz}

\definecolor{ranking}{HTML}{FF00FF}
\definecolor{coalition}{HTML}{00FFFF}
\definecolor{selected}{HTML}{FFFF00}

\newcommand{\panelGap}{0.69cm}
\newsavebox{\rankingsPanel}
\newsavebox{\profilePanel}
\newsavebox{\coalitionsPanel}

\tikzset{
  panel/.style={
    baseline=(current bounding box.center),font=\small,
    text=black,line cap=round,line join=round
  },
  vertex/.style={
    circle,draw=black,line width=.6pt,minimum size=8.2mm,
    inner sep=0pt,outer sep=0pt,font=\small\bfseries
  },
  rank vertex/.style={vertex,font=\small\bfseries\boldmath},
  included rank/.style={rank vertex,draw=black,fill=ranking!50},
  excluded rank/.style={rank vertex,draw=black,fill=white},
  b vertex/.style={vertex,fill=white},
  dot casing/.style={draw=black,line width=2.7pt,line cap=round,dash pattern=on 0pt off 4pt},
  dot fill/.style={draw=selected,line width=1.8pt,line cap=round,dash pattern=on 0pt off 4pt},
  dotted vertex/.style={b vertex,postaction={dot casing},postaction={dot fill}},
  dotted column/.style={preaction={dot casing},dot fill},
  selected vertex/.style={b vertex,draw=black,line width=2.1pt,postaction={draw=coalition,line width=1.3pt}},
  selected rank/.style={included rank,draw=black,line width=2.1pt,postaction={draw=ranking,line width=1.3pt}},
  row box/.style={draw=ranking,line width=1.2pt,preaction={draw=black,line width=1.9pt}},
  edge/.style={draw=black,line width=.75pt},
  dashed edge/.style={edge,draw=black,densely dashed},
  grid/.style={draw=black,line width=.4pt},
  row mark/.style={draw=ranking,line width=1.1pt,preaction={draw=black,line width=1.8pt}},
  column mark/.style={
    draw=coalition,line width=1.2pt,preaction={draw=black,line width=1.9pt}
  }
}

\pgfmathsetmacro{\hexRadius}{1.32}
\pgfmathsetmacro{\cubeSide}{1.52}
\pgfmathsetmacro{\cubeDepth}{.80}
\pgfmathsetmacro{\cubeHalfWidth}{(\cubeSide+\cubeDepth)/2}
\pgfmathsetmacro{\frontTop}{(\cubeSide-\cubeDepth)/2}

\DeclareMathVersion{lm}
\SetSymbolFont{operators}{lm}{OT1}{lmr}{m}{n}
\SetSymbolFont{letters}{lm}{OML}{lmm}{m}{it}
\SetSymbolFont{symbols}{lm}{OMS}{lmsy}{m}{n}
\SetSymbolFont{largesymbols}{lm}{OMX}{lmex}{m}{n}
\DeclareMathVersion{lmbold}
\SetSymbolFont{operators}{lmbold}{OT1}{lmr}{bx}{n}
\SetSymbolFont{letters}{lmbold}{OML}{lmm}{b}{it}
\SetSymbolFont{symbols}{lmbold}{OMS}{lmsy}{b}{n}
\SetSymbolFont{largesymbols}{lmbold}{OMX}{lmex}{m}{n}
\newcommand{\figurefont}{%
  \fontencoding{T1}\fontfamily{lmr}\fontseries{m}\fontshape{n}%
  \fontsize{10.95}{13.6}\selectfont
  \renewcommand{\bfdefault}{bx}%
  \renewcommand{\boldmath}{\mathversion{lmbold}}%
  \mathversion{lm}}
\newcommand{\figureframe}[1]{\hbox{\kern1mm\vbox{\kern1mm\hbox{#1}\kern1mm}\kern1mm}}

\newtheorem{theorem}{Theorem}
\newtheorem{lemma}{Lemma}
\newtheorem{corollary}{Corollary}

\newcommand{\R}{\mathbb{R}}
\newcommand{\cD}{\mathscr{D}}
\makeatletter
\renewcommand\@makefnmark{\hbox{\textsuperscript{\fontsize{7pt}{7pt}\selectfont\@thefnmark}}}
\makeatother

\title{Rows and Columns: Gibbard's Theorems on Restricted Domains}
\DeclareRobustCommand{\affil}{\normalfont\small Stanford University}
\author[Giorgio Farace]{Giorgio Farace\\[2pt]\affil}
\date{}

\begin{document}

\begin{abstract}
A strict preference profile can be written as a zero-one matrix with individuals as rows and pairwise comparisons as columns. We use this representation to prove a unified generalization of \citeauthor{g73}'s \citeyearpar{g73,g77} voting theorems and show how their conclusions can diverge under natural restrictions on preferences.

\medskip
\noindent December 2026.
\end{abstract}

\maketitle

\section{Introduction}

\citeauthor{g73}'s \citeyearpar{g73} celebrated dictatorship theorem and its generalization to random voting \citep{g77} assume an unrestricted domain: voters can rank alternatives in any order. Both theorems fail on the single-peaked domain but hold on the single-dipped domain, although one is obtained from the other simply by reversing every ranking. Why?

We represent a strict preference profile as a binary matrix with one row per voter and one column per pair of alternatives. In these terms, \citet{g77} shows that every strategy-proof voting rule is a lottery over strategy-proof rules depending on a single row or column. We prove that on domains satisfying a geometric condition we call \emph{isometry}, every strategy-proof rule can be written as a nonnegative combination of such rules plus a constant vector whose entries may be negative. Gibbard's conclusions turn on whether the constant can always be set to zero.

We characterize exactly when the two conclusions diverge. Under single-peakedness, only the endpoints can be ranked last, but under single-dippedness every alternative can. We call the ability to rank each alternative below all those that can outrank it \emph{relative lastness}. On isometric domains, this condition is necessary and sufficient---within every triple for the dictatorship theorem, across the entire set for the random voting theorem.

\section{Setup and notation}

Let $A$ be a finite set of at least three alternatives and $N$ a finite set of at least two voters. Let $\mathscr L$ denote the set of all strict rankings of $A$ and fix a nonempty domain $\cD\subseteq\mathscr L$. The \emph{permutohedron graph} on $\mathscr L$ joins two rankings that differ by a swap of adjacent alternatives (Figure~\ref{fig:matrix}a). The distance between two rankings in this graph equals the number of pairs of alternatives they order differently; along any shortest path, each such pair is swapped exactly once. We say that $\cD$ is \emph{isometric} if it contains a shortest path between any two of its rankings \citep[see][]{sato13}.

\begin{figure}[t]
\centering
{\figurefont%
\sbox{\profilePanel}{%
\begin{tikzpicture}[panel,y=1.2cm]
\draw[grid] (0,1.04) rectangle (2.16,2.72)
            (0,1.46)--(2.16,1.46)
            (0,1.88)--(2.16,1.88)
            (0,2.30)--(2.16,2.30)
            (.72,1.04)--(.72,2.72)
            (1.44,1.04)--(1.44,2.72);
\draw[row box] (-2.12,1.88) rectangle (2.16,2.30);
\draw[column mark] (0,1.04) rectangle (.72,2.72);
\draw[dotted column] (1.44,1.04) rectangle (2.16,2.72);
\foreach \x/\pair in {.36/ab,1.08/ac,1.80/cb}
  \node at (\x,2.51) {$\pair$};
\foreach \y/\i/\rank/\u/\v/\w in {2.09/1/abc/1/1/0,1.67/2/bac/0/1/0,1.25/3/cba/0/0/1}{
  \node[anchor=east,inner sep=0pt] at (-.20,\y) {$R_\i=\rank$};
  \node at (.36,\y) {\u};
  \node at (1.08,\y) {\v};
  \node at (1.80,\y) {\w};
}
\end{tikzpicture}}%
\sbox{\rankingsPanel}{%
\begin{tikzpicture}[panel]
  \foreach \rank/\angle in {abc/180,bac/120,bca/60,cba/0,cab/-60,acb/-120}
    \coordinate (\rank) at (\angle:\hexRadius);
  \draw[edge] (abc)--(acb)--(cab)--(cba);
  \draw[row mark] (abc)--(bac)--(bca)--(cba);
  \foreach \rank in {bac,bca,cba}{
    \node[included rank] (rank-\rank) at (\rank) {$\rank$};
  }
  \node[selected rank] (rank-abc) at (abc) {$abc$};
  \foreach \rank in {acb,cab}{
    \node[excluded rank] at (\rank) {$\rank$};
  }
\end{tikzpicture}}%
\sbox{\coalitionsPanel}{%
\begin{tikzpicture}[panel]
  \coordinate (v100) at (-\cubeHalfWidth,\frontTop);
  \coordinate (v101) at (\frontTop,\frontTop);
  \coordinate (v110) at (-\cubeHalfWidth,-\cubeHalfWidth);
  \coordinate (v111) at (\frontTop,-\cubeHalfWidth);
  \foreach \front/\back in {100/000,101/001,110/010,111/011}
    \coordinate (v\back) at ([shift={(\cubeDepth,\cubeDepth)}]v\front);

  \draw[dashed edge] (v110)--(v010)--(v000) (v010)--(v011);
  \draw[edge] (v100)--(v000)--(v001)--(v011)--(v111)
              (v101)--(v001);
  \draw[edge,preaction={draw=white,line width=2pt}]
    (v100)--(v101)--(v111)--(v110)--cycle;

  \foreach \v in {000,010,011,101,110}
    \node[b vertex] at (v\v) {\v};
  \node[b vertex] at (v111) {111};
  \node[selected vertex] at (v100) {100};
  \node[dotted vertex] at (v001) {001};
\end{tikzpicture}}%
\resizebox{\linewidth}{!}{\figureframe{%
\begin{tabular}{@{}c@{\hspace{\panelGap}}c@{\hspace{\panelGap}}c@{}}
  \usebox{\rankingsPanel} & \usebox{\profilePanel} & \usebox{\coalitionsPanel} \\[2mm]
  \small (a) & \small (b) & \small (c)
\end{tabular}}}}
\caption{(a) The permutohedron graph on three alternatives, with the single-peaked domain on $a<b<c$ in pink. (b) A three-voter profile, with ranking $abc$ in pink. (c) The hypercube of coalitions. Solid blue and dotted yellow outlines identify columns $ab$ and $cb$, respectively.}
\label{fig:matrix}
\end{figure}

A preference profile $R=(R_i)_{i\in N}\in\cD^N$ can be represented as a binary matrix (Figure~\ref{fig:matrix}b). Row~$i$ records voter~$i$'s ranking $R_i$. For each pair of alternatives, fix an orientation $ab$. The corresponding column $X^{ab}(R)\in\{0,1\}^N$ has $i$th entry $1$ if $R_i$ ranks $a$ above $b$ and $0$ otherwise. Two alternatives $a$ and $b$ are \emph{rivals} if they can be ranked in either order in $\cD$ or, equivalently, if $X^{ab}$ is nonconstant. We say that $\cD$ satisfies \emph{relative lastness} within $B\subseteq A$ if each alternative in $B$ can be ranked below all its rivals in $B$. A domain is \emph{Condorcet} if pairwise majority is transitive at every odd-sized profile.\footnote{The unrestricted, single-dipped and single-peaked domains are all isometric. Only the first two satisfy relative lastness within $A$, and only the last two are Condorcet.}

Each column identifies a coalition of voters. The vertices of the hypercube $\{0,1\}^N$ represent coalitions, two of which are adjacent if they differ by a single voter (Figure~\ref{fig:matrix}c). A swap changes exactly one entry of the matrix, moving one row along an edge of the permutohedron graph and one column along an edge of the hypercube.

A (voting) \emph{rule} $F:\cD^N\to\Delta(A)$ assigns each profile $R$ a lottery over alternatives, with $F_w(R)$ denoting the probability of selecting $w$. Write $[w]$ for the lottery degenerate at $w$. A rule is \emph{deterministic} if it assigns a degenerate lottery to every profile; it is \emph{strategy-proof} if no voter benefits from misreporting their ranking, that is, if $u\cdot F(R)\ge u\cdot F(R_i',R_{-i})$ for every profile $R$, voter $i$, report $R_i'\in\cD$ and utility function $u$ representing $R_i$. We call a strategy-proof rule a \emph{row rule} if it depends only on one voter's ranking and a \emph{column rule} if it selects between $a$ and $b$ based only on $X^{ab}$. We call a mixture of row and column rules a \emph{Gibbard lottery}.

\section{Main theorem and corollaries}

To motivate the theorem, note that on the single-peaked domain on $a<b<c$, $b$ is never ranked last. Hence the coalitions preferring $a$ to $b$ and $c$ to $b$ are necessarily disjoint (Figure~\ref{fig:matrix}). Let the column rule $J^{xb}$ select $[x]$ if every voter ranks $x$ above $b$, and $[b]$ otherwise. Since at most one coalition can contain every voter, at least one of $J^{ab}$ and $J^{cb}$ must select $[b]$. Subtracting $[b]$ from their sum leaves the deterministic rule $F_0:=J^{ab}+J^{cb}-[b]$.\footnote{Hence $F_0$ is a median rule with $|N|-1$ phantom ballots at $b$ \citep{moulin80}.}

Since subtracting a constant does not affect incentives, $F_0$ inherits strategy-proofness from the two column rules. Yet it is not a Gibbard lottery: a deterministic rule can only be a mixture of copies of itself, but $F_0$ is neither a row rule, since every voter can affect the outcome, nor a column rule, since it has three possible outcomes.

More generally, consider representations of the form
\begin{equation}\label{eq:rep}
 F=\kappa+\sum_i\alpha_i\rho_i+\sum_j\beta_j\gamma_j,
\end{equation}
where $\kappa\in\R^A$, the coefficients are nonnegative, and the two sums range over finitely many row and column rules, respectively. We call the row and column rules in \eqref{eq:rep} its \emph{components}. Setting $\kappa=0$ recovers precisely the Gibbard lotteries. Can we write every strategy-proof rule like this? If so, when can we dispense with the constant? When with the rows?

\begin{theorem}\label{thm:main}
Let $\cD$ be isometric. Every strategy-proof rule admits representation \eqref{eq:rep}. Moreover,
\begin{enumerate}[label=\textup{(\alph*)},leftmargin=*,nosep]
\item Every deterministic strategy-proof rule admits a representation with ${\kappa=0}$ if and only if relative lastness holds within every triple.
\item Every strategy-proof rule admits a representation with ${\kappa=0}$ if and only if relative lastness holds within $A$.
\item Every strategy-proof rule admits a representation with $\alpha_i=0$ for all $i$ if and only if $\cD$ is a Condorcet domain.
\end{enumerate}
\end{theorem}

On the unrestricted domain, every alternative can be ranked last. We therefore recover three classical results.

\begin{corollary}\label{cor:gibbard}
On the unrestricted domain,
\begin{enumerate}[label=\textup{(\alph*)},leftmargin=*,nosep]
\item Every deterministic strategy-proof rule with at least three possible outcomes is a \emph{dictatorship on its range}: some voter always obtains the possible outcome they rank highest \citep{g73,s75}.
\item Every strategy-proof rule is a Gibbard lottery \citep{g77}.
\item Every strategy-proof rule that is \emph{unanimous}, that is, selects the alternative ranked first whenever all voters report the same ranking, is a \emph{random dictatorship}: a mixture of rules each of which always selects a fixed voter's first-ranked alternative \citep[Corollary~1]{g77}.\footnote{The proof of Theorem~\ref{thm:main}(a) likewise gives (c) on any isometric domain with relative lastness within triples and at least three possible first choices (see \citealp{csz14}).}
\end{enumerate}
\end{corollary}

\begin{figure}[t]
\centering
{\figurefont\scalebox{0.9}{\figureframe{%
\begin{tikzpicture}[
  x=1.06bp,y=1.06bp,
  text=black,line cap=round,line join=round,
  rank vertex/.style={
    circle,draw=black,fill=white,line width=.6pt,minimum size=25bp,
    inner sep=0pt,outer sep=0pt,font=\small\bfseries\boldmath
  },
  peaked vertex/.style={rank vertex,fill=ranking!50},
  dipped vertex/.style={rank vertex,fill=coalition!50},
  rear edge/.style={draw=black,line width=.75pt},
  front edge/.style={draw=black,line width=.75pt,preaction={draw=white,line width=3pt}},
  dipped rear edge/.style={draw=coalition,line width=1.1pt,preaction={draw=black,line width=1.8pt}},
  peaked edge/.style={draw=ranking,line width=1.1pt,preaction={draw=white,line width=4pt},postaction={draw=black,line width=1.8pt},postaction={draw=ranking,line width=1.1pt}},
  gone edge/.style={draw=black,line width=.75pt,dash pattern=on 4pt off 3.2pt},
  gone peaked edge/.style={draw=ranking,line width=1.1pt,dash pattern=on 4pt off 3.2pt,preaction={draw=black,line width=1.8pt,dash pattern=on 4pt off 3.2pt}},
  gone dipped edge/.style={draw=coalition,line width=1.1pt,dash pattern=on 4pt off 3.2pt,preaction={draw=black,line width=1.8pt,dash pattern=on 4pt off 3.2pt}},
  dipped edge/.style={draw=coalition,line width=1.1pt,preaction={draw=white,line width=4pt},postaction={draw=black,line width=1.8pt},postaction={draw=coalition,line width=1.1pt}}
]
\coordinate (abcd) at (-137.5000,18.8377);
\coordinate (abdc) at (-92.3488,68.4724);
\coordinate (acbd) at (-126.5158,-19.3443);
\coordinate (acdb) at (-70.3805,-7.8917);
\coordinate (adbc) at (-36.2135,79.9250);
\coordinate (adcb) at (-25.2293,41.7430);
\coordinate (bacd) at (-105.6301,7.5539);
\coordinate (badc) at (-60.4789,57.1886);
\coordinate (bcad) at (-62.7760,-41.9118);
\coordinate (bcda) at (25.2293,-41.7430);
\coordinate (bdac) at (27.5264,57.3575);
\coordinate (bdca) at (70.3805,7.8917);
\coordinate (cabd) at (-83.6617,-68.8101);
\coordinate (cadb) at (-27.5264,-57.3575);
\coordinate (cbad) at (-51.7918,-80.0939);
\coordinate (cbda) at (36.2135,-79.9250);
\coordinate (cdab) at (60.4789,-57.1886);
\coordinate (cdba) at (92.3488,-68.4724);
\coordinate (dabc) at (51.7918,80.0939);
\coordinate (dacb) at (62.7760,41.9118);
\coordinate (dbac) at (83.6617,68.8101);
\coordinate (dbca) at (126.5158,19.3443);
\coordinate (dcab) at (105.6301,-7.5539);
\coordinate (dcba) at (137.5000,-18.8377);
\fill[black!15] (abcd) -- (acbd) -- (cabd) -- (cbad) -- (bcad) -- (bacd) -- cycle;
\draw[gone edge] (acbd) -- (acdb);
\draw[rear edge] (acdb) -- (cadb);
\draw[rear edge] (acdb) -- (adcb);
\draw[gone edge] (cabd) -- (cadb);
\draw[rear edge] (cadb) -- (cdab);
\draw[rear edge] (cdab) -- (dcab);
\draw[rear edge] (cdab) -- (cdba);
\draw[dipped rear edge] (adbc) -- (adcb);
\draw[dipped rear edge] (adcb) -- (dacb);
\draw[dipped rear edge] (dabc) -- (dacb);
\draw[dipped rear edge] (dacb) -- (dcab);
\draw[dipped rear edge] (dcab) -- (dcba);
\draw[gone edge] (abcd) -- (acbd);
\draw[front edge] (abdc) -- (badc);
\draw[gone edge] (acbd) -- (cabd);
\draw[gone edge] (bacd) -- (badc);
\draw[front edge] (badc) -- (bdac);
\draw[front edge] (bcda) -- (bdca);
\draw[front edge] (bdac) -- (dbac);
\draw[front edge] (bdac) -- (bdca);
\draw[front edge] (bdca) -- (dbca);
\draw[gone edge] (cabd) -- (cbad);
\draw[front edge] (dabc) -- (dbac);
\draw[front edge] (dbac) -- (dbca);
\draw[front edge] (dbca) -- (dcba);
\draw[gone dipped edge] (abcd) -- (abdc);
\draw[dipped edge] (abdc) -- (adbc);
\draw[dipped edge] (adbc) -- (dabc);
\draw[gone peaked edge] (abcd) -- (bacd);
\draw[gone peaked edge] (bacd) -- (bcad);
\draw[gone peaked edge] (bcad) -- (cbad);
\draw[gone peaked edge] (bcad) -- (bcda);
\draw[peaked edge] (bcda) -- (cbda);
\draw[gone peaked edge] (cbad) -- (cbda);
\draw[peaked edge] (cbda) -- (cdba);
\draw[peaked edge] (cdba) -- (dcba);
\foreach \rank in {acdb,cadb,acbd,badc,bdac,bdca,cabd,cdab,dbac,dbca}
  \node[rank vertex] at (\rank) {$\rank$};
\foreach \rank in {bacd,bcad,bcda,cbad,cbda,cdba}
  \node[peaked vertex] at (\rank) {$\rank$};
\foreach \rank in {abdc,adbc,adcb,dabc,dacb,dcab}
  \node[dipped vertex] at (\rank) {$\rank$};
\foreach \rank in {abcd,dcba}{
  \begin{scope}[shift={(\rank)}]
    \begin{scope}
      \clip (-14,-14) rectangle (14,0);
      \node[peaked vertex] at (0,0) {\phantom{$\rank$}};
    \end{scope}
    \begin{scope}
      \clip (-14,0) rectangle (14,14);
      \node[dipped vertex] at (0,0) {\phantom{$\rank$}};
    \end{scope}
    \node[font=\small\bfseries\boldmath,inner sep=0pt] at (0,0) {$\rank$};
  \end{scope}
}
\foreach \rank in {abcd,acbd,bacd,bcad,cabd,cbad}{
  \node[circle,minimum size=25bp,inner sep=0pt,fill=white,fill opacity=.62,draw=white,line width=1.4pt] at (\rank) {};
  \node[circle,minimum size=25bp,inner sep=0pt,draw=black,line width=.75pt,dash pattern=on 2.4pt off 1.8pt,font=\small\bfseries\boldmath,text=black!55] at (\rank) {$\rank$};}
\end{tikzpicture}}}}
\caption{The permutohedron graph on $\{a,b,c,d\}$. The single-peaked (pink) and single-dipped (blue) domains on $a<b<c<d$ and the domain of rankings that do not place $d$ last (solid) are all isometric.}
\label{fig:lastness}
\end{figure}
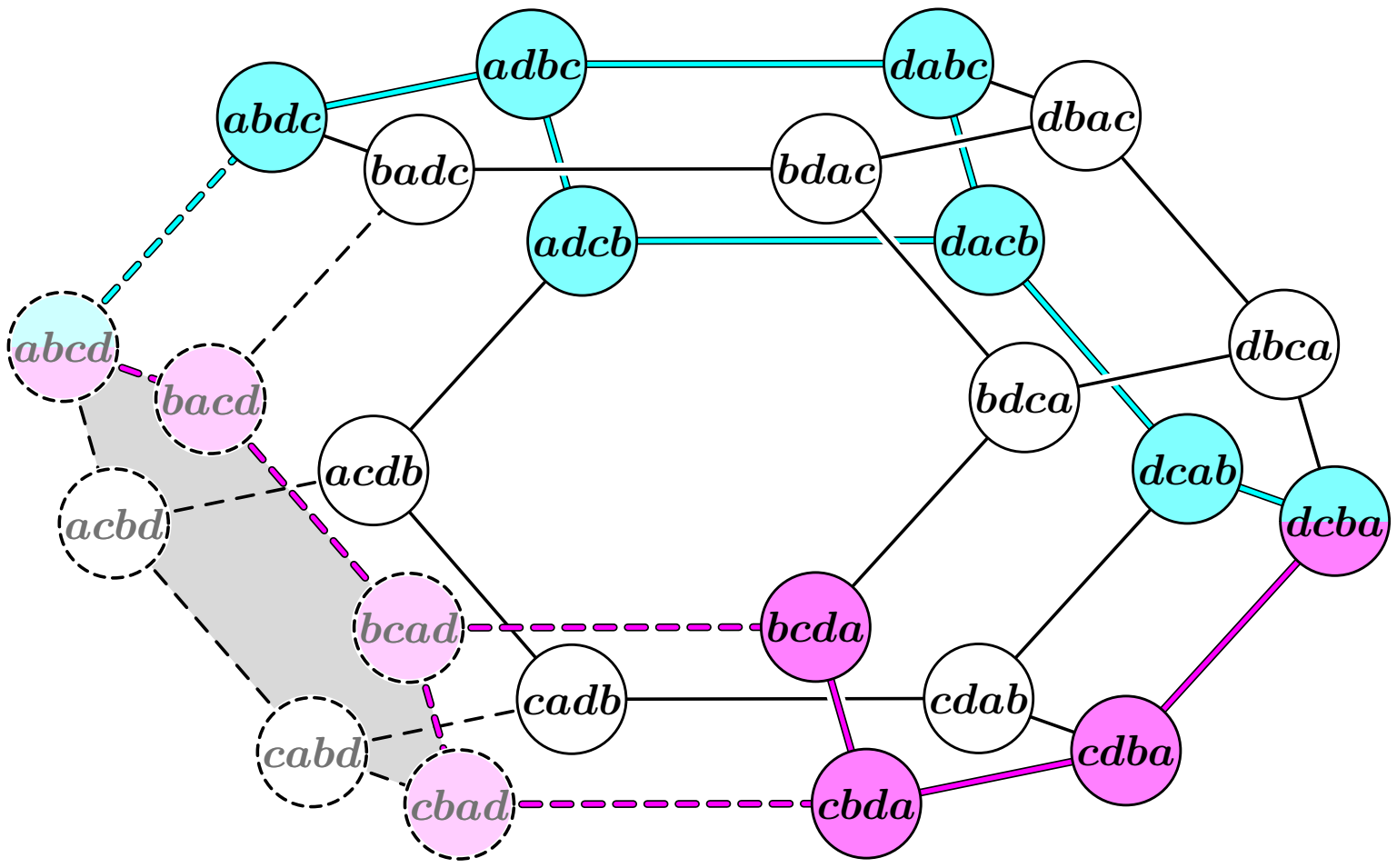

The random voting theorem implies the dictatorship theorem on any domain. On isometric domains, the converse holds for rules that never randomize when all voters report the same ranking. We therefore impose no unanimity requirement, as doing so would conceal any divergence between the two theorems.

\begin{corollary}\label{cor:separation}
Let $\cD$ be isometric and suppose every deterministic strategy-proof rule with at least three possible outcomes is a dictatorship on its range, and let $F$ be a strategy-proof rule that is not a Gibbard lottery. Then
\begin{enumerate}[label=\textup{(\alph*)},leftmargin=*,nosep]
\item $F$ randomizes at some profile of identical rankings.
\item $F$ assigns positive probability, possibly at different profiles, to three alternatives that can be ranked in all six orders.
\end{enumerate}
\end{corollary}

On isometric domains, majority voting can cycle if and only if some triple admits all six orders. Thus, by Corollary~\ref{cor:separation}(b), Gibbard's conclusions stand or fall together on Condorcet domains. Their divergence requires at least four alternatives, as illustrated in Figure~\ref{fig:lastness}. Reversing every ranking exchanges the single-peaked and single-dipped domains, preserving isometry and the Condorcet property yet overturning both conclusions.

Now remove the six rankings that place $d$ last (the shaded face) and their edges, all dashed in Figure~\ref{fig:lastness}. The remaining domain is isometric and every triple still admits all six orders, yet $d$ can never come last. Hence only the dictatorship theorem survives. Indeed, $F_1=\frac12(J^{ad}+J^{bd}+J^{cd}-[d])$ is strategy-proof but not a Gibbard lottery and not unanimous: even when everyone reports $abdc$, it selects $a$ and $b$ with equal probability.

\section{Proofs}

\begin{lemma}\label{lem:local}
Let $\cD$ be isometric and $e=(R_i,R_i')$ a swap raising $a$ above $b$.
\begin{enumerate}[label=\textup{(\alph*)},leftmargin=*,nosep]
\item $F$ is strategy-proof if and only if, for every such swap and every $R_{-i}$,
\begin{equation}\label{eq:dir}
F(R_i',R_{-i})-F(R_i,R_{-i})=\delta_i(e,R_{-i})([a]-[b])
\end{equation}
for some $\delta_i(e,R_{-i})\geq 0$.
\item If $F$ is strategy-proof, there exist nonnegative functions $g_i,h_i$ such that
\begin{equation}\label{eq:mag}
\delta_i(e,R_{-i})=g_i(e)+h_i(X_{-i}^{ab}).
\end{equation}
The functions can be normalized so that $\min_e g_i(e)=0$ for each $a,b$.
\end{enumerate}
\end{lemma}

\begin{proof}
Part (a) is Remark~2(i) of \citet{cho16}. We prove (b). Write $\Delta_i^e$ for the change in a function of the profile when voter $i$ makes swap $e$ raising $a$ above $b$. For $j\ne i$ and a swap $f$ raising $c$ above $d$, commutativity of differences gives
\[
(\Delta_j^f\delta_i)([a]-[b])=(\Delta_i^e\delta_j)([c]-[d]).
\]
For distinct pairs, both sides vanish since $[a]-[b]$ and $[c]-[d]$ are linearly independent. Since rankings agreeing on $ab$ are connected by swaps preserving $ab$, we may write $\delta_i(e,z)$, where $z=X_{-i}^{ab}$. If $f$ also raises $a$ above $b$, then $\Delta_j^f\delta_i=\Delta_i^e\delta_j$. Since $\delta_j$ depends on $i$'s ranking only through its $ab$ entry, the right-hand side is independent of $e$. Hence every flip in $z$ shifts all $\delta_i(e,z)$ equally. Set $h_i(z)=\min_e\delta_i(e,z)\ge0$. Then $g_i(e)=\delta_i(e,z)-h_i(z)$ is nonnegative and independent of $z$.
\end{proof}

\begin{proof}[Proof of Theorem~\ref{thm:main}]
Fix an orientation $p=(a,b)$ for each pair of rivals and call a swap raising $a$ above $b$ an \emph{$ab$ swap}. For any $\R^A$-valued function $H$, write $\widehat H_w=H_w-\min H_w$.

\emph{Step 1. Obtain the representation.} For each pair $p=(a,b)$, choose for every voter $i$ an $ab$ swap $e_i$ with $g_i(e_i)=0$. Restricting each voter to the two rankings in $e_i$ yields a function $H$ on $\{0,1\}^N$ satisfying, by \eqref{eq:dir}--\eqref{eq:mag},
\[
H(1,z)-H(0,z)=h_i(z)([a]-[b]),
\]
where $z\in\{0,1\}^{N\setminus\{i\}}$ lists the other voters' entries. Thus only $H_a,H_b$ vary, their sum is constant, and $H_a$ is nondecreasing. Set $P^p=\widehat H\circ X^{ab}$. For each threshold $\theta$, selecting $[a]$ if $H_a(X^{ab})\geq\theta$ and $[b]$ otherwise defines a column rule. Integrating these rules over $[\min H_a,\max H_a]$ gives $P^p$, a nonnegative combination of finitely many column rules.

Let $Y=F-\sum_pP^p$. Since an $ab$ swap changes only $X^{ab}$, \eqref{eq:dir}--\eqref{eq:mag} give
\[
\Delta_i^eY=g_i(e)([a]-[b]).
\]
Fix a profile $R^*$ and set $Y_i(R_i)=Y(R_i,R^*_{-i})$. Since $\Delta_i^eY=\Delta_i^eY_i$, every swap leaves $Y-\sum_i\widehat Y_i$ unchanged. Connectedness therefore gives $Y=\kappa+\sum_i\widehat Y_i$. Each nonzero $\widehat Y_i$ has constant coordinate sum and rescales to a row rule by Lemma~\ref{lem:local}(a). This proves \eqref{eq:rep}, with $\kappa_w=\min_R Y_w(R)$.

\emph{Step 2. Eliminate the constant.} Let $C=\operatorname{supp}F:=\{v\in A:F_v(R)>0\text{ for some }R\}$. Suppose relative lastness holds within $C$. By \eqref{eq:dir}, swaps involving alternatives outside $C$ have zero effect, so all components vanish there. For $w\in C$, choose $r$ ranking $w$ below all its rivals in $C$. Along shortest paths from $r$, $w$ can only rise relative to these rivals. Hence $Y_w$ and every $P^p_w$ attain their minima at $r^N$, where all voters report $r$. Since $\min P^p_w=0$, we obtain $\kappa_w=\min Y_w=F_w(r^N)\geq0$. Thus $\kappa$ is a nonnegative combination of constant column rules, proving sufficiency in (b).

Conversely, suppose relative lastness fails at $w$ within $B\subseteq A$, and let $V$ be its $k\geq2$ rivals in $B$. As in our opening example, at least one $J^{vw}$ always selects $[w]$. Hence
\[
U=\frac{\sum_{v\in V}J^{vw}-[w]}{k-1}
\]
is a strategy-proof rule. Fix $v\in V$ and a swap $r'\to r$ raising $v$ above $w$. At $r^N$, $U$ selects $v$ with probability $1/(k-1)$. This probability falls to zero if \emph{any} voter switches to $r'$. In a Gibbard lottery, every row or column rule contributing to this probability must therefore respond to every voter's $vw$ swap. Only $vw$ column rules can do so. Each $v\in V$ therefore requires weight at least $1/(k-1)$, totaling $k/(k-1)>1$. Taking $B=A$ proves necessity in (b). Taking $B$ to be a triple gives $k=2$, making $U$ deterministic and proving necessity in (a).

\emph{Step 3. Restrict to triples.} A triple $T$ is \emph{unrestricted} if the restriction $\cD|_T$ of $\cD$ to $T$ contains all six rankings. Shortest paths remain shortest upon restriction to $T$, after deleting repetitions. Thus every edge of $\cD|_T$ is induced by a swap, and $\cD|_T$ is either the entire hexagon or a path of at most three edges (Figure~\ref{fig:matrix}a). Two observations follow by inspection of Figure~\ref{fig:matrix}a. (i) Unless $T$ is unrestricted, all swaps of a given pair in $T$ restrict to the same edge. (ii) If relative lastness holds within $T$ and each alternative can rank first, $T$ is unrestricted.

\emph{Step 4. Eliminate rows.} By \eqref{eq:mag}, row rules can be dropped if and only if $g_i\equiv0$, that is, $\delta_i(e,z)$ is the same for all $ab$ swaps $e$. If no triple is unrestricted, let $e,e'$ be $ab$ swaps of voter~$i$. By Step~3(i), shortest paths between their initial rankings, and between their final rankings, preserve every comparison involving $a$, hence $F_a$ by \eqref{eq:dir}, so $\delta_i(e,z)=\delta_i(e',z)$. On an unrestricted triple $\{a,b,d\}$, the row rule selecting the alternative of $\{a,b,d\}$ that voter~$i$ ranks highest has $\delta_i=1$ and $\delta_i=0$ on swaps restricting to $bad\to abd$ and $dba\to dab$, respectively, whereas columns alone make $\delta_i$ depend only on $z$.

Finally, if majority cycles along $a,b,d,a$, pairwise intersections of the strict majorities yield rankings restricting to $abd,bda,dab$, whose unique shortest paths cover the hexagon. Conversely, one ranking restricting to each of $abd,bda,dab$ yields a majority cycle. Hence $\cD$ is Condorcet if and only if no triple is unrestricted, proving (c).

\emph{Step 5. Eliminate columns under determinism.} Suppose relative lastness holds within every triple and $F(r^N)=[f(r)]$ for all $r$. If $|C|\leq2$, Step~2 applies. For a swap $e=(r',r)$ raising $a$ above $b$, switching voters in every order from $(r')^N$ to $r^N$ realizes every $z$. Since the changes sum to $[f(r)]-[f(r')]$, we have $\delta_i(e,z)>0\implies f(r')=b,\ f(r)=a$. Thus swaps never affect alternatives outside $f(\cD)$, so connectedness gives $C=f(\cD)$. Moreover, successive switches to $r$ weakly increase expected utility for every utility representing $r$. Hence $f(r)$ is the alternative of $C$ that $r$ ranks highest, and Step~3(ii) makes every triple in $C$ unrestricted. For distinct $a,b,d\in C$, choose a swap $e=(r',r)$ restricting to $dba\to dab$. Since $f(r')=f(r)$, $\delta_i(e,z)=0$ for every $i,z$. Hence $h_i\equiv0$. Pairs involving alternatives outside $C$ have $\delta_i=0$ by Step~2. Thus $Y=F$ and $\kappa=0$, since every coordinate vanishes at some $r^N$, proving (a).
\end{proof}

\begin{proof}[Proof of Corollary~\ref{cor:gibbard}]
$\mathscr L$ satisfies relative lastness within $A$, so Theorem~\ref{thm:main}(b) gives (b). Wherever a Gibbard lottery is degenerate, each positive-weight component selects the same alternative. For (a), every component thus equals $F$; with three possible outcomes, $F$ is a row rule, hence a dictatorship on its range. For (c), whenever all voters report the same ranking, every component selects the top alternative of that ranking; since $|A|\ge3$, it is a row rule selecting its voter's top alternative.
\end{proof}

\begin{proof}[Proof of Corollary~\ref{cor:separation}]
Relative lastness holds within every triple, since otherwise Step~2 constructs a nondictatorial deterministic strategy-proof rule with three outcomes. Step~5 requires determinism only at identical reports, proving (a). By Step~2, relative lastness fails at some $w$ within $\operatorname{supp}F$. Maximize the number of its rivals above $w$, then follow a shortest path raising another rival $v$ above $w$. Some rival $u$ must first fall below $w$. Thus $u,w,v$ rank first among themselves initially, immediately before $v$ overtakes $w$, and immediately afterwards, respectively. Step~3(ii) proves (b).
\end{proof}

\small
\setlength{\bibsep}{0pt}

\end{document}